\documentclass[twocolumn,groupedaddress,superscriptaddress,amsmath,amssymb,prl,aps,reprint]{revtex4-2}
\usepackage{graphicx}
\usepackage{color}
\usepackage{amsmath}
\usepackage{amssymb}
\usepackage{amsthm}
\usepackage{amsfonts}
\usepackage{braket}
\usepackage{mathtools}
\usepackage{courier}
\usepackage{hyperref}
\usepackage{orcidlink}
\usepackage[normalem]{ulem}
\usepackage{enumitem}
\usepackage[title]{appendix}

\DeclareMathOperator{\diag}{diag}
\newcommand*\dd{\mathop{}\!\mathrm{d}}

\newtheorem{lemma}{Lemma}

\begin{abstract} 
    Electron transfer in structured environments combines coherent tunnelling, dissipation, and vibrations. Memory effects and large Hilbert spaces make simulation challenging. We present an exact method to map baths between tree geometries, introducing additional excitation pathways that reduce truncation error. We simulate a 60-mode thermal bath on a superconducting processor, varying spectral density to separate broadband thermalisation from resonant transfer and frequency renormalisation. Our method applies to any Gaussian bath, offering a route to scalable quantum simulation of open systems.
\end{abstract}

\begin{document}

\title{
Thermalisation and vibrationally assisted electron transfer on a digital quantum computer
} 
\date{\today}

\author{Lewis.~W.~Anderson~\orcidlink{0000-0003-0269-3237}}
\email{lewis.anderson@ibm.com}
\affiliation{IBM Research, Winchester, SO21 2JN, United Kingdom}
\author{Kate~V.~Marshall~\orcidlink{0009-0001-8513-8353}}
\affiliation{IBM Research, Winchester, SO21 2JN, United Kingdom}
\author{David~Galvin}
\affiliation{The Hartree Centre, STFC, Sci-Tech Daresbury, Warrington WA4 4AD, United Kingdom}
\author{Dilhan~Manawadu~\orcidlink{0000-0002-3575-8060}}
\thanks{Present address: Department of Chemistry, University of Liverpool, Crown Street, Liverpool, L69 7ZD.}
\affiliation{The Hartree Centre, STFC, Sci-Tech Daresbury, Warrington WA4 4AD, United Kingdom}
\author{Massimilliano~Esposito}
\affiliation{IBM Research, Winchester, SO21 2JN, United Kingdom}
\author{Christopher~Willby}
\thanks{Work completed during an internship at IBM Research.}
\affiliation{IBM Research, Winchester, SO21 2JN, United Kingdom}
\author{Ivan~Rungger~\orcidlink{0000-0002-9222-9317}}
\affiliation{National Physical Laboratory, Hampton Road, Teddington TW11 0LW, United Kingdom}
\affiliation{Department of Computing, Security and Mathematics, Royal Holloway, University of London, Egham, TW20 0EX, United Kingdom}
\author{Jason~Crain~\orcidlink{0000-0001-8672-9158}}
\affiliation{IBM Research, Winchester, SO21 2JN, United Kingdom}
\affiliation{Department of Physics, Clarendon Laboratory, University of Oxford, Oxford OX1 3QU, United Kingdom}
\author{Lachlan~P.~Lindoy~\orcidlink{0000-0002-1888-6490}}
\email{lachlan.lindoy@npl.co.uk}
\affiliation{National Physical Laboratory, Hampton Road, Teddington TW11 0LW, United Kingdom}

\maketitle

\textit{Introduction -- }
Electronic energy and charge transfer between donor and acceptor states are central to light harvesting and charge separation in photosynthesis~\cite{Fuller2014}, charge generation in organic photovoltaics~\cite{Falke2014}, and transport through molecular junctions~\cite{thoss2018}. 
Molecular vibrations and solvent fluctuations influence these processes by dissipating energy, renormalising electronic transitions, and opening additional transfer pathways~\cite{Garg1985, may2008charge}. 
In particular, underdamped vibrations near resonance with an electronic energy gap can coherently exchange energy with the electronic degrees of freedom modifying energy and charge transfer pathways~\cite{Chin2013, Fuller2014}.

Rate theories are successful when electronic coherence and environmental memory can be neglected on the timescale of population transfer~\cite{Marcus1956, may2008charge}, while perturbative master equations are successful when electronic-vibrational coupling is weak~\cite{Redfield1957, BreuerPetruccione}.  
When electronic coupling, environmental reorganisation energy, vibrational frequencies, and thermal energy are all comparable, however, it is often necessary to treat the full coupled electronic and nuclear dynamics.

 Open quantum system methods provide a natural framework for these coupled dynamics, treating the electronic degrees of freedom of the donor and acceptor as an open system embedded within a structured environment. This physics is captured by the spin-boson model~\cite{Garg1985, may2008charge}, where the electronic two-level system couples to a bath of harmonic oscillators representing the nuclear modes.
Systematically convergent classical methods provide powerful and often sufficient descriptions across a range of regimes~\cite{lacroix2026tensornetworkmethodsnonperturbative,Tamascelli2019,Tanimura2020,lindoy2025,goulko2025transient}.  
However, treating structured, finite temperature environments, long-lived memory, and complex interacting systems remains computationally challenging.  
Quantum simulation offers an alternative route in which the open quantum system and its dynamics are represented directly on quantum hardware, with the potential to alleviate the classical bottlenecks associated with long lived memory effects and large Hilbert spaces.

Quantum simulations of bosonic environments have been proposed and demonstrated on analogue~\cite{leppakangas2018quantum,kang2024seeking,sun2025quantum,so2025quantum} and digital~\cite{gajewski2026} platforms, but often require simplified environments described using a small number of vibrational modes~\cite{sun2025quantum,gajewski2026}. 
Realistic structured environments require larger numbers of modes and greater freedom in their frequencies and couplings.
Superconducting digital quantum computers offer a way to address this, but are limited by qubit connectivity and costly encoding of bosonic Fock spaces onto qubits.

\begin{figure*}[t]
    \centering
    \includegraphics{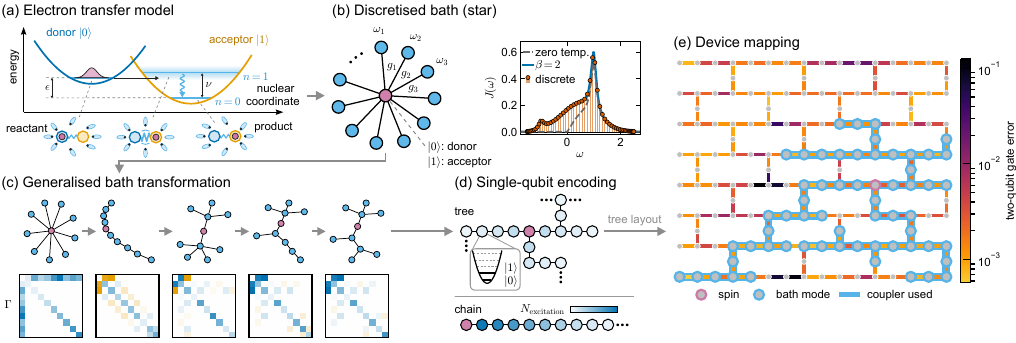}
    \caption{(a) Vibrationally assisted electron transfer between donor, $\ket{0}$, and acceptor, $\ket{1}$, states along a collective reaction coordinate. 
    (b) Discrete bosonic bath in star geometry and example bath discretisation. (c) Generalised bath transformation from star bath into tree. Top: interaction topology, bottom: coupling matrix $\mathbf{\Gamma}$. 
    (d) Truncation of each mode to one qubit.  Shading shows schematic mode excitation for a chain and tree.
    (e) Optimised 60-mode tree on \texttt{ibm\_boston}.  Colours denote calibrated two qubit gate errors.}
    \label{fig: figure 1}
\end{figure*}

We introduce a Generalised Bath Transformation (GBT), an exact method to transform Gaussian environments between arbitrary tree geometries, to address both challenges associated with digital quantum simulation of bosonic environments.
Standard chain bath geometries contain a single pathway for environmental excitations to propagate. 
When the environment modes are truncated to a single qubit encoding, excitations can saturate the Hilbert space of individual modes leading to unphysical backflow of the excitation into the system.  
Branched tree geometries provide multiple pathways, keeping local occupations low, and reducing the errors introduced when restricting the Hilbert space dimension of each mode. 
Tuning these geometries to the device connectivity and error profile, we simulate electron transfer coupled to a 60-mode finite temperature non-Markovian bath on an IBM quantum computer \texttt{ibm\_boston}, capturing how strongly coupled, underdamped vibrational modes impact the dynamics. 
 
\textit{Model -- } We study vibrationally assisted electron transfer within the spin-boson model framework (see Fig.~\ref{fig: figure 1}(a,b)).  The donor and acceptor states are represented by a two-level system coupled to a bosonic environment describing molecular and solvent vibrational degrees of freedom.  We consider a system described by the Hamiltonian~\cite{Garg1985,leggett1987dynamics} $\hat{H} = \hat{H}_{\text{S}} + \hat{H}_{\text{SB}} + \hat{H}_{\text{B}}$,
where $\hat{H}_{\text{S}} = \frac{\epsilon}{2}\hat{\sigma}_z + \frac{\Delta}{2}\hat{\sigma}_x$ describes the two-level system with bias $\epsilon$ and tunnel coupling $\Delta$, while $\hat{H}_{\text{SB}}$ and $\hat{H}_{\text{B}}$ account for the system-bath interactions and the bosonic environment, respectively. These have the forms
\begin{align}\label{eqn: systbath coupling}
\hat{H}_{\text{SB}}
=& \int_0^\infty \dd\omega \; \sqrt{J(\omega)}\;\hat{\sigma}_z\otimes( \hat{a}^\dagger_{\omega} + \hat{a}_{\omega}),\\
\hat{H}_{\text{B}}
=& \int_0^\infty \dd\omega \;\omega \hat{a}_{\omega}^\dagger \hat{a}_{\omega},
\end{align}
where $\hat{a}^\dagger_\omega$ is the bosonic creation operator at frequency $\omega$. 
The influence of the environment is fully characterised by the spectral density $J(\omega)$, which determines the distribution of vibrational modes and their coupling strengths~\cite{BreuerPetruccione}.

We use a bath spectral density consisting of an Ohmic term with a Gaussian cutoff, representing a continuum of low frequency environmental fluctuations typical of condensed phase environments \cite{leggett1987dynamics}, with an optional underdamped Brownian-oscillator at frequency $\nu$, representing an individual molecular vibration \cite{Garg1985}:
\begin{equation}
  J(\omega) = \left[\frac{\pi}{10}\,\omega\,e^{-(\omega/\omega_c)^2}
  + \frac{2\lambda\nu^2\,\omega}{4\left(\omega^2-\nu^2\right)^2 + \omega^2}\right]\Theta(\omega)
  \label{eqn: spectral_density}
\end{equation}
where $\Theta(\omega)$ is the Heaviside function, and the cutoff frequency $\omega_c$, underdamped vibrational mode frequency $\nu$, and its reorganisation energy $\lambda$ are varied between experiments. We consider dynamics starting from an initial state $\ket{0} \otimes \frac{e^{-\beta \hat{H}_\text{B}}}{\mathrm{Tr}[e^{-\beta \hat{H}_\text{B}}]}$, and use the thermofield doubles method~\cite{Tamascelli2019} to handle finite temperature dynamics using an effective finite temperature spectral function $J_\beta(\omega) = \operatorname{sgn}(\omega)\,J(|\omega|)/(1 - e^{-\beta\omega})$ and consider inverse temperature $\beta=2$, corresponding to a regime where thermal, electronic and vibrational energies are all comparable (approximately room temperature for $\Delta\approx 400$ cm$^{-1}$). We consider both symmetric ($\epsilon=0$) and biased ($\epsilon=1.1$) transfer, where $\epsilon=1.1$ gives rise to an electronic splitting $\Omega_\epsilon=\sqrt{\epsilon^2+\Delta^2}\approx1.5$. 

We discretise the bath using a set of $N_\text{b}$ modes with frequencies $\{\omega_k\}$ and couplings $\{g_k\}$, using the orthogonal polynomial method~\cite{devega2015how}, obtaining a spectral density of the effective bath $J_\beta^\text{disc}(\omega)=\sum_{k=1}^{N_\text{b}} |g_{k}|^2 \delta(\omega-\omega_{k})$.
An example continuous and discretised spectral density is shown in Fig.~\ref{fig: figure 1}(b), further details of all baths considered are given in the supplemental material (SM)~\cite{supp}.

\textit{Generalised bath transformation -- }
On quantum processors without all-to-all connectivity, the \emph{star-topology} (see Fig.~\ref{fig: figure 1}(b)), obtained above, defined by $\hat{H}$ (Eq.~\ref{eqn: systbath coupling}), must be transformed into one with geometry matching the device coupling to avoid costly SWAP operations. As we show below, this geometry also determines how accurately each mode is captured when treated as a single qubit.
We can rewrite the part of $\hat{H}$ acting on a discretised bath as
\begin{equation}\label{eqn: sysbath hamiltonian}
    \hat{H}_{\text{SB}} + \hat{H}_{\text{B}} = 
    \begin{pmatrix}
        \hat{\sigma}_z &\vec{a}^\dagger
    \end{pmatrix}
    \mathbf{\Gamma}
    \begin{pmatrix}
        \hat{\sigma}_z\\ \vec{a}
    \end{pmatrix}, \quad\mathbf{\Gamma} \coloneqq
\begin{pmatrix}
    0 & \vec{\kappa}^t\\
    \vec{\kappa} & \mathbf{\Omega}
\end{pmatrix}
\end{equation}
where $\vec{a} \coloneqq (\hat{a}_{\omega_1},\hat{a}_{\omega_2},\dots,\hat{a}_{\omega_{N_\text{b}}})$, 
$\vec{\kappa}=(g_{1}, g_{2},\dots, g_{\omega_{N_\text{b}}})$ and $\mathbf{\Omega} = \diag(\omega_{1},\omega_{2},\dots, \omega_{N_b})$.

This representation is not unique. Given an $N_\text{b}\times N_\text{b}$ unitary matrix $\mathbf{U}$, we can define a new set of bath modes $\vec{b}\coloneqq\mathbf{U}^\dagger\vec{a}$ and coupling matrix, $\mathbf{\tilde{\Gamma}}=(1\oplus\mathbf{U}^\dagger)\mathbf{\Gamma}(1\oplus\mathbf{U})$ 
to rewrite the Hamiltonian as
$
    \hat{H}_{\text{SB}} + \hat{H}_{\text{B}} = 
    \begin{pmatrix}
        \hat{\sigma}_z &\vec{b}^\dagger
    \end{pmatrix}
    \mathbf{\tilde{\Gamma}}
    \begin{pmatrix}
        \hat{\sigma}_z & \vec{b}
    \end{pmatrix}^\mathsf{T}.
$
By carefully choosing transformation $\mathbf{U}$, or a series of transformations $\mathbf{U}=\prod_i\mathbf{U}_i$, we can transform the topology of the spin and bath modes to give any arbitrary connectivity defined by the position of non-zero values in $\mathbf{\tilde{\Gamma}}$. However, finding the $\mathbf{U}$ to perform an arbitrary transformation is non-trivial. Transformations from the star to chain~\cite{Chin2010, Prior2010}, multi-chain~\cite{huh2014linear} and star-chain~\cite{burghardt2012non} topologies are known, and a mapping onto balanced trees was recently introduced for tensor network impurity solvers~\cite{Zhan2026}. To allow more flexibility in our system topology, we developed the GBT, which generalises this to an exact unitary transformation between any two tree topologies. This works by recursively transformating between star and chain topologies on different subsets of bath modes as shown in Fig.~\ref{fig: figure 1}(c). Full details are given in SM~\cite{supp}.

\textit{Device Mapping -- } 
We truncate each bath to two Fock states~\cite{tong2022provably} and map these to qubit states~\cite{macridin2018digital,li2023efficient} $\ket{0}$ and $\ket{1}$, Fig.~\ref{fig: figure 1}(d).
Using $X_i,Y_i,Z_i$ to represent Pauli operators acting on bath mode qubit $i$, bosonic on-site energy terms are $\hat{b}_i^{\dagger}\hat{b}_i\rightarrow (1-Z_i)/2$, spin-boson interaction terms are $\hat{\sigma}_z(\hat{b}_i^{\dagger}+\hat{b}_i)\rightarrow Z_\text{spin}X_i/2$ and boson-boson coupling terms are $(\hat{b}_i^{\dagger}\hat{b}_j+\hat{b}_i\hat{b}_j^\dagger)\rightarrow(X_iX_j+Y_iY_j)/4$. We generate first order Trotter steps for $\hat{H}$ evolution -- composed of single qubit rotations for the bosonic on-site and spin-only terms; and two-qubit rotations via two CZ gates for spin-boson and boson-boson interactions.

We compare the typical choice of geometry, a chain bath onto a line of qubits, with a tree generated from the GBT. For the tree, we use a mixed integer programming (MIP) algorithm to find a geometry and qubit assignment which consists of three branches of equal mode number and chosen to maximise the product $\prod_{\langle i,j\rangle}(1-\mathcal{E}^{\text{CZ}}_{\langle i,j\rangle})$ over the couplers use $\langle i,j\rangle$ where $\mathcal{E}^\text{CZ}_{\langle i,j\rangle}$ is the gate-error for CZ acting between qubits $i$ and $j$. Further details on our MIP algorithm are in SM~\cite{supp}.

\begin{figure}[t]
    \centering
    \includegraphics[width=0.95\linewidth]{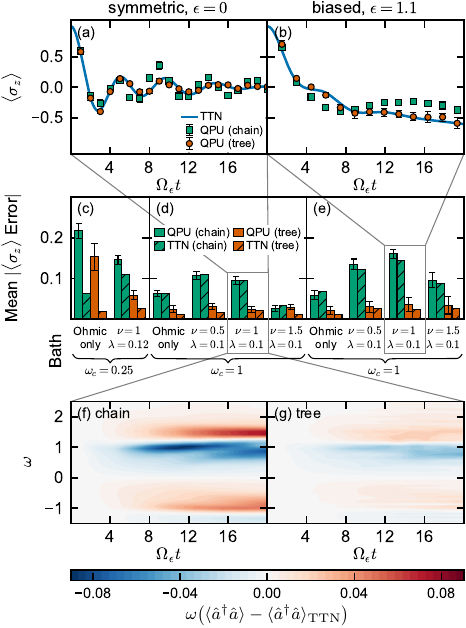}
    \caption{Device simulations (\texttt{ibm\_boston}) of (a) symmetric and (b) biased electron transfer at $\beta=2$ for an Ohmic bath with an underdamped mode at $\nu=1$, compared to converged tree-tensor-network (TTN) calculations.
  (c-e) mean $\langle \sigma_z\rangle$ error relative to the TTN baseline over $\Omega_\epsilon t \in [0, 20]$ for (c) $\epsilon=0$, $\omega_c=0.25$, (d) $\epsilon=0$, $\omega_c=1$, and (e) $\epsilon=1.1$, $\omega_c=1$. TTN (chain) and TTN (tree) represent TTN simulations using the same 60-mode discretisation, interaction graph, and local Bosonic Fock space truncation as the corresponding device simulations. 
  (f) and (g) present the deviation of the frequency-weighted, star-representation occupations from reference obtained from TTN simulations of the symmetric model using chain and tree geometries (SM~\ref{app:frequency_bath_pops}).}
    \label{fig: figure 2}
\end{figure}

\textit{Bath Geometry and Truncation -- }
Fig.~\ref{fig: figure 2} compares device simulations using the GBT and a conventional chain representation, in each case using a single qubit per bath mode. 
For the chain representation, spurious late-time oscillations in $\langle\sigma_z\rangle$ arise for symmetric electron transfer, while long-time population transfer is suppressed for biased systems, leading to mean $\langle\sigma_z\rangle$ errors of up to 0.2 (compared to a range of 2). 
The GBT closely reproduces the tensor network reference, with appreciable errors only at long times where circuits are deepest.
Across the parameter regimes considered, the GBT produces consistently smaller time averaged $\left\langle\sigma_z \right\rangle$ errors than the chain, with errors reduced by up to a factor of five, despite the GBT circuits being 1.5 times deeper.
Tensor network simulations of the chain and tree geometries with the same single qubit truncation show comparable errors, suggesting that these improvements come from the tree using the limited bosonic Hilbert space more effectively, better capturing energy redistribution during electron transfer.

\begin{figure}[t]
    \centering
    \includegraphics[width=\linewidth]{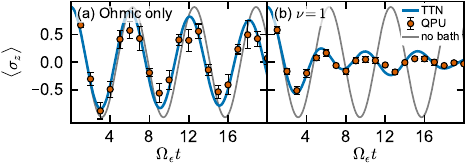}
    \caption{Symmetric electron transfer ($\epsilon=0$, $\beta=2$) with a bath consisting of (a) an Ohmic background with Gaussian cutoff $\omega_c=0.25$ only and  (b) an Ohmic background with Lorentzian peak with $\lambda=0.12$ at frequency $\nu=1$. QPU results use an optimised 60 bath mode tree geometry on \texttt{ibm\_boston} device.  Blue lines show converged TTN references and the grey lines show bath free dynamics.}
    \label{fig: figure 3}
\end{figure}

The frequency weighted bath occupation errors in the star basis, $\delta E_k(t) = \omega_k \left[n_k(t) - n_k^{\rm ref}(t)\right]$, show this mechanism directly (Fig.~\ref{fig: figure 2}(f,g); calculation details in SM~\cite{supp} Sec.~\ref{app:frequency_bath_pops}).
The chain mapping incorrectly redistributes energy within the environment, underestimating energy transfer near resonance ($\omega=1$) while overpopulating higher frequency modes.
This behaviour arises as energy must propagate through a single pathway, allowing truncated modes to saturate leading to unphysical backflow of the excitations and incorrect energy transfer into the residual bath.
In contrast, the tree geometry provides several pathways for distributing this energy and as a consequence exhibits only small deviations across the bath frequency range, including near resonance.

\textit{Electron Transfer Dynamics -- } With the GBT validated, we now consider how the structured environment modifies electron transfer.
For a low frequency Ohmic environment with $\omega_c=0.25$, the spectral weight at the electronic transition is negligible (Fig.~\ref{fig: bath discretisation}), resulting in weak relaxation between electronic eigenstates.  
The bath primarily causes slow fluctuations of the donor-acceptor energy gap, weakly damping coherent oscillations in $\left\langle \sigma_z \right\rangle$ without inducing significant relaxation, as observed in Fig.~\ref{fig: figure 3}(a).

Introducing an underdamped vibration resonant with the bare electronic tunnelling frequency, $\nu=\Delta$, Fig.~\ref{fig: figure 3}(b) alters the dynamics in two ways.  
The vibration hybridises with the electronic transition, leading to a significant renormalisation in the tunnelling frequency.  
The resulting vibronic state couples to the residual environment, resulting in new energy transfer pathways that enhance thermalisation towards equilibrium electronic state populations.

\begin{figure}[t]
    \centering
    \includegraphics[width=0.95\linewidth]{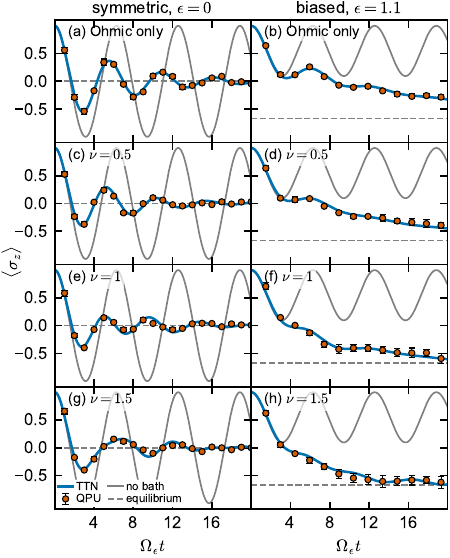}
    \caption{Vibrational resonance in symmetric (a,c,e,g) and biased  (b,d,f,h) electron transfer reactions at $\beta=2$. Panels (a,b) display Bosonic environments consisting of an Ohmic background only with $\omega_c=1$. Panels (c--h) feature the same background with a vibrational mode and $\lambda=0.1$ at various $\nu$. Dashed lines present the thermal equilibrium occupation of the uncoupled two-level system and grey lines present bath-free dynamics.}
    \label{fig: figure 4}
\end{figure}
Fig.~\ref{fig: figure 4} shows the effect of the vibrational resonance for an Ohmic environment
 with $\omega_c=1$ and a range of different conditions for the resonant vibrational mode.  
In the absence of the resonant vibrational mode, the larger Ohmic environment cutoff frequency increases spectral weight at the electronic transition causing more significant frequency shifts and dampings than observed in Fig.~\ref{fig: figure 3}(a).  
In the presence of an underdamped vibration we observe enhanced relaxation and frequency renormalisation with the largest effect at resonance $\nu=\Delta$ Fig.~\ref{fig: figure 4}(e).
Fits to damped oscillations (SM~\cite{supp}~\ref{sec: fitting}) show two dominant frequency contributions 0.85 and 1.30 from the TTN reference and $0.83\pm0.07$ and $1.31\pm0.04$ from hardware results.

For a biased system, $\epsilon=1.1$, $\left\langle \sigma_z \right\rangle$ thermalises to a non-zero value. With a purely Ohmic environment (Fig.~\ref{fig: figure 4}(b)) there is little spectral weight at $\Omega_\epsilon$, leading to slow relaxation.
An off-resonant vibrational mode $\nu=0.5$ only leads to minor modification of the dynamics (Fig.~\ref{fig: figure 4}(d)) but as the vibrational frequency approaches $\Omega_\epsilon$ relaxation is enhanced, and for $\nu=1.5$ the system approaches its equilibrium value for $\Omega_\epsilon t \gtrsim 15$ (Fig.~\ref{fig: figure 4}(h)).
The hardware results reproduce the tensor network dynamics across all environments considered, capturing both the resonance dependent damping of coherent tunnelling and the accelerated relaxation observed in the biased electron transfer reactions.

\textit{Conclusion -- } 
We have simulated vibrationally assisted electron transfer in a structured finite temperature environment on a superconducting quantum processor, capturing vibronic hybridisation, the associated tunnelling frequency renormalisation and enhanced electron transfer, and thermal relaxation.
These simulations are enabled by the GBT, a method that exactly maps baths between arbitrary tree geometries. 
The resultant tree structured bath introduces additional excitation pathways that reduce truncation error, while allowing the circuit to be optimised for the quantum processor's connectivity and error profile.
For the 60-mode finite temperature environment considered here, this reduces errors by up to a factor of five relative to the standard chain representation and accurately captures long-time electron transfer dynamics.

As the GBT acts only on the bath Hamiltonian, it applies to any system coupled linearly to a Gaussian bosonic or fermionic environment.  Extensions include multi-site excitonic energy transfer~\cite{Ishizaki2009,gajewski2026}, nonequilibrium heat transport~\cite{dunnett2021}, correlated bath, such as spatially separated emitters coupled to a common waveguide~\cite{Kannan2020}, and fermionic impurity models that arise in dynamic mean field theory descriptions of correlated electronic systems~\cite{Georges1996}.
These combine interacting many-body dynamics, structured finite temperature environments, and long propagation times making them  promising targets for quantum simulation as hardware scale and quality improve and quantum error correction becomes available.
Our results show that bath geometry is an important consideration for quantum simulations of open quantum systems, and provide a route for accurate digital quantum simulation of large scale open quantum systems.

\textit{Acknowledgements -- }We thank Fausto Martelli and Ben Jaderberg for helpful discussions during early stages of this work. This work was supported by the Hartree National Centre for Digital Innovation, a UK Government-funded collaboration between STFC and IBM. LPL and IR acknowledge support from the Engineering and Physical Sciences Research Council (Grant No. EP/Z53318X/1) and the UK Department for Business, Innovation, Science and Trade through the UK National Quantum Technologies Programme.

\textit{Data Availability Statement --} 
The data that support the findings of this study are available upon reasonable request. 

\bibliographystyle{apsrev4-2}
\bibliography{refs}

\clearpage
\newpage
\onecolumngrid

\setcounter{secnumdepth}{3} 

\setcounter{section}{0}
\setcounter{equation}{0}
\setcounter{footnote}{0}
\setcounter{figure}{0}

\renewcommand{\thesection}{S.\Roman{section}}
\renewcommand{\theequation}{S\arabic{equation}}
\renewcommand{\thefigure}{S\arabic{figure}}
\renewcommand{\thefootnote}{*\arabic{footnote}}

\begin{center}
    \textbf{\small SUPPLEMENTAL MATERIAL}
\end{center}

\section{Bath discretisation}

\begin{figure*}[b]
\includegraphics{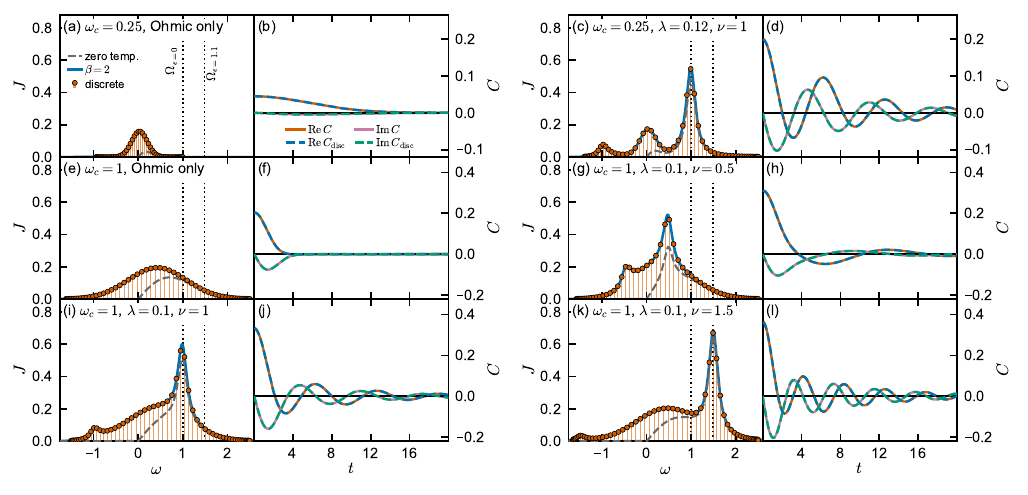}
    \caption{Panels (a,c,e,g,i,k) show continuous and discretised bath spectral densities for all six bath models considered in this work. Panels (b,d,f,h,j,l) correspond to bath-bath correlation functions for the continuous and discretised versions of each bath. Vertical lines at frequency $\Omega_{\epsilon=0}$ and $\Omega_{\epsilon=1.1}$ correspond to the resonant frequency of the spin mode at symmetric $\epsilon=0$ and biased $\epsilon=1.1$ respectively.}
    \label{fig: bath discretisation}
\end{figure*}

Six different spectral functions of the form \eqref{eqn: spectral_density} were used to define baths used in this work. Discretisation was performed using $N_b=60$ bath modes in all cases using an orthonormal polynomial discretisation described in Ref.~\cite{devega2015how} on the frequency range $[\omega_\text{min}, \omega_\text{max}]$. For the $\omega_c = 0.25$ Ohmic-only bath in Fig.~\ref{fig: bath discretisation}(a) we used $\omega_\text{max}=1$. For all other baths we used $\omega_\text{max}=2.5$. $\omega_\text{min}$, which is negative for the thermofield doubles representation. The value of $\omega_\text{min}$ was chosen for each bath such that the integrated spectral weight discarded at frequencies $\omega>\omega_\text{max}$ was equal to that discarded at frequencies $\omega<\omega_\text{max}$, computed via direct numerical integration. 

The continuous and discretised spectral densities $J(\omega)$ for each of the six baths are shown in Fig.~\ref{fig: bath discretisation}. In each case, we confirmed that the discretised bath was faithful over the simulation time of interest by comparing the bath-bath correlation $C(t)$ functions for the continuous and discretised baths finding good agreement between the two in all cases. The continuous and discrete bath-bath correlation functions are also shown in Fig.~\ref{fig: bath discretisation}.

Fig.~\ref{fig: bath discretisation} also shows the resonant frequencies $\Omega_{\epsilon=0}$ and $\Omega_{\epsilon=1.1}$ for the spin mode in the $\epsilon=0$ and $\epsilon=1.1$ regime respectively. From this, we can see how the low cut off frequency $\omega_c$ Ohmic only bath in Fig.~\ref{fig: bath discretisation}(a) has negligible spectral density at the resonant frequency. Baths with the larger $\omega_c$ have significant spectral density at the resonant frequencies and the most significant spectral density at these positions occurs when a Lorentzian peak is near to these resonance frequency, as is the case for $\nu=1=\Omega_{\epsilon=0}$ and $\nu=1.5\approx\Omega_{\epsilon=2.2}$.

\section{Generalised bath transformations}

When using a discrete bath, the Hamiltonian for a system degree of freedom linearly coupled with the bath can be written as
\begin{equation}\label{eqn: sysbath hamiltonian supp}
    \hat{H}_{\text{SB}} + \hat{H}_{\text{B}} = 
    \begin{pmatrix}
        \hat{L} &\vec{a}^\dagger
    \end{pmatrix}
    \mathbf{\Gamma}
    \begin{pmatrix}
        \hat{L}\\ \vec{a}
    \end{pmatrix}, \quad\mathbf{\Gamma} \coloneqq
\begin{pmatrix}
    0 & \vec{\kappa}^t\\
    \vec{\kappa} & \mathbf{\Omega}
\end{pmatrix}
\end{equation}
where $\hat{L}$ is some operator acting on the system, $\vec{a} \coloneqq (\hat{a}_{\omega_1},\hat{a}_{\omega_2},\dots,\hat{a}_{\omega_{N_\text{b}}})$, 
$\vec{\kappa}=(g_{1}, g_{2}, g_{3},\dots)$ and $\mathbf{\Omega} = \diag(\omega_{1},\omega_{2},\dots, \omega_{N_b})$. Since this system has all bath sites coupled to a central system site it is referred to as a \emph{star-topology} (see Fig.~\ref{fig: figure 1}(b)).

Given any $N_\text{b}\times N_\text{b}$ unitary matrix $\mathbf{U}$, one can rewrite the Hamiltonian in~\eqref{eqn: sysbath hamiltonian supp} in terms of a new set of bath modes as 
\begin{equation}\label{eqn: transformed sysbath hamiltonian}
    \hat{H}_{\text{SB}}+\hat{H}_\text{B} = 
    \begin{pmatrix}
        \hat{L} &\vec{b}^\dagger
    \end{pmatrix}
    \mathbf{\tilde{\Gamma}}
    \begin{pmatrix}
        \hat{L}\\ \vec{b}
    \end{pmatrix},
\end{equation}
where $\vec{b} = (b_1, b_2, \dots, b_{N_{\text{b}}})\coloneqq \mathbf{U}\vec{a}$ is a transformed set of Bosonic modes and 
\begin{equation}\label{eqn: transformed coupling}
    \mathbf{\tilde{\Gamma}} \coloneqq
    \begin{pmatrix}
        0 & \vec{\tilde{\kappa}}^t\\
        \vec{\tilde{\kappa}} & \mathbf{\tilde{\Omega}}
    \end{pmatrix}
    = \begin{pmatrix}
        1 & \vec{0}^t\\
        \vec{0} & \mathbf{U}^\dagger
    \end{pmatrix}
    \mathbf{\Gamma}
    \begin{pmatrix}
        1 & \vec{0}^t\\
        \vec{0} & \mathbf{U}
    \end{pmatrix}
\end{equation}
is a transformed coupling matrix. It is is easy to confirm that~\eqref{eqn: transformed sysbath hamiltonian} is equivalent to~\eqref{eqn: sysbath hamiltonian supp} and that $\vec{b}$ obey the usual Bosonic commutation relations, provided $\mathbf{U}$ is unitary. In this way, it is possible to transform between different bath topologies by choosing $\mathbf{U}$ to generate $\tilde{\mathbf{\Gamma}}$ with a desired structure. Of course, depending on the values $\mathbf{\Gamma}$ and the desired topology (i.e., position of non-zero values in resulting $\tilde{\mathbf{\Gamma}}$), it is not necessarily easy to find the corresponding $\mathbf{U}$.

In the following, we outline our algorithm for computing $\mathbf{U}$ allowing us to transform between any two tree-like bath geometries. Our method works by recursively applying chain-to-star transformations and star-to-chain transformations to different blocks of the coupling matrix $\mathbf{\Gamma}$. An example of such a general transformation is shown in Fig.~\ref{fig: figure 1}(c) where, beginning with a star bath, we perform a series of transformations to give an specified tree geometry. In the following, we describe how to implement our algorithm for arbitrary bath transformation, beginning with the building blocks of a star-to chain transformation and arbitrary connectivity to star transformation.\\

\subsubsection{Arbitrary geometry to star transformation}\label{subsec: arb to star trans}

The first building block of our algorithm is the ability to transform to a star geometry. 
Suppose we have a generic coupling matrix of the form
\begin{equation}
    \mathbf{\Gamma} =
    \begin{pmatrix}
        \alpha & \vec{\kappa}^t\\
        \vec{\kappa} & \mathbf{M}
    \end{pmatrix},
\end{equation}
where the first row/column corresponds to the mode we want to be the centre of the star and $\mathbf{M}$ is a Hermitian matrix with arbitrary coupling topology.  We compute $\mathbf{U}$ via a standard matrix diagonalization of $\mathbf{M}$, $\mathbf{U}^\dagger \mathbf{M} \mathbf{U} = \widetilde{\mathbf{\Omega}}$. The full coupling matrix is transformed into the star form by applying the unitary transformation $\mathbf{\widetilde{\Gamma}} = \mathbf{U'}^\dagger \mathbf{\Gamma} \mathbf{U'}$
where 
\begin{equation}
    \mathbf{U'} = 
    \begin{pmatrix}
        1 & \vec{0}^t \\
        \vec{0} & \mathbf{U}
    \end{pmatrix}.
\end{equation}
The resulting coupling matrix $\mathbf{\widetilde{\Gamma}}$ and corresponding basis describe bath modes with bare frequencies given by the diagonal elements of $\widetilde{\mathbf{\Omega}}$ which coupled directly to the system with coupling parameters $\mathbf{U}^\dagger \vec{\kappa}$

\subsubsection{Star to chain transformation}\label{subsec: star to chain trans}

The second building block of our generic bath transformation algorithm involves transforming a star geometry to a chain. Given a coupling map in a star geometry of the form, 
\begin{equation}
    \mathbf{\Gamma} =
    \begin{pmatrix}
        0 & \vec{\kappa}^t\\
        \vec{\kappa} & \mathbf{\Omega}
    \end{pmatrix},
\end{equation}
where $\mathbf{\Omega}$ is a diagonal matrix, we seek to construct $\mathbf{U}$ such that it induces a transformation given by $\eqref{eqn: transformed coupling}$ where the resulting $\tilde{\mathbf{\Gamma}}$ gives a chain geometry. We do this via the sequential reaction coordinate mapping method in \cite{huh2014linear}, which we describe here.

We start by setting the first column of $\mathbf{U}$ to be $\vec{\kappa}/||\vec{\kappa}||_2$. Then populate the rest of the columns of $\mathbf{U}$ using a Gram-Schmidt procedure, initialising the columns randomly. The result of this will be unitary $\mathbf{U}$ that generates $\vec{\tilde{\kappa}} =: \mathbf{U}\vec{\kappa} = (||\kappa||_2,0,0,\dots)$, i.e., a single bath mode coupled to the system, and $\mathbf{\tilde{\Omega}} = \mathbf{U}^\dagger \mathbf{\Omega}\mathbf{U}$ that is dense with possible all-to-all coupling between the bath modes.

Following this step we have the following transformed coupling matrix for the bath degrees of freedom matrix,
\begin{equation}
    \mathbf{\tilde{\Omega}} = 
    \begin{pmatrix} 
        \omega_0 & \vec{\eta} \\
        \vec{\eta} & \mathbf{M}
    \end{pmatrix}
\end{equation} 
where $\omega_0$ is the frequency of the first chain site, $\vec{\eta}$ is a vector of the coupling of this first chain site to the rest of the bath and $\mathbf{M}$ is the coupling matrix for the remaining bath.  At this point we generate the transformation matrix, $\mathbf{U}$ to transform $\mathbf{M}$ to the star representation (using the steps above) and apply the transformation matrix,
\begin{equation}
    \begin{pmatrix}
        1 & \vec{0}_{\mathrm{dim}(\mathbf{M})}^t \\
        \vec{0}_{\mathrm{dim}(\mathbf{M})} & \mathbf{U}
    \end{pmatrix}.
\end{equation}
This will transform the coupling system to the regime where we have the system coupling to a single bath mode, $b_1$, and the remaining bath couples to $b_1$ with a star topology coupling.  If we now reapply this process to a submatrix of the coupling matrix that excludes the original system site, treating $b_1$ as the system, we can grow the length of the chain while retaining a star representation for the remaining bath. This is done recursively until all bath modes are converted into a single chain.

\subsubsection{Arbitrary tree transformation}\label{subsec: arb tree trans}

We can now combine these two transformations to construct an algorithm for generically transforming between any two tree geometries. An example of the overall procedure is shown in Fig.~\ref{fig: figure 1}(c). Given an arbitrary initial geometry, the first thing we do is transform it into a star as described in Sec.~\ref{subsec: arb to star trans}. Next, we apply a permutation matrix to the coupling matrix $\mathbf{\Gamma}$ to order the Bosonic modes in order of increasing bare frequency. This will affect which modes are grouped together as part of the successive transformations. Such a step is not necessary and will not affect the geometry of the system, however the ordering chosen will affect the coupling and bare energies of the resulting bath, however, and different choices may favour different simulation methods. Ordering according to energy typically reduces the amount of entanglement generated in the bath and is therefore common for classical simulation methods. We make such a choice here for simplicity.

We now use the graph, $G$, describing our target tree geometry to guide a series of transformations. Starting from the root node in $G$ (corresponding to the spin site), we count the number of branches originating from the root node as well as the number of nodes contained within each branch. For $m$ branches of sizes $d_1>d_2\dots>d_m$, we order the modes in order of bare frequency $\omega_1 > \omega_2>\dots>\omega_{N_\text{b}}$ and partition  them in a round-robin format,

\begin{equation}
\{1,2,\dots,N_\text{b}\}\rightarrow\{1, (D+1),(2D+1),\dots,(d_1-1)D+1\}, \quad \{2,(D+2),(2D+2),\dots,(d_2-1)D+1\}, \dots.
\end{equation}
which helps to approximately balance the total bare-frequencies of modes between different partitions. 

We identify each partition with a subgraph made up of the bath modes it contains and the original root node. For each of these, we apply a star-to-chain transformation by applying the method in  Sec.~\ref{subsec: star to chain trans} to the corresponding submatrix of $\mathbf{\Gamma}$. The resulting transformation matrix $\mathbf{U}$ has block-diagonal form with blocks of size $1$ (for the root node)$,d_1,d_2,\dots,d_m$. For example, for the target tree shown on the right of Fig.~\ref{fig: figure 1}(c), two branches of sizes 4 and 5 are identified, and the star-to-multichain transformation is applied to the corresponding partitions to go from the geometry in first column of Fig.~\ref{fig: figure 1}(c), to the second.

Next for each of the chains produced in the previous step, we perform a tree-to-star transformation to the first Boson mode in the chain - which will become the centre of the new star - followed by the other Boson modes in the chain. An example is shown in the transformation from the second geometry in Fig.~\ref{fig: figure 1}(c), to the third. 

We now have a coupling matrix corresponding to a tree where the first layer of leaves matches the first layer of target $G$ and the remaining leaves are in a star shape. To continue our algorithm, we traverse down one layer in $G$, where the children of the first node (which now corresponds to bath sites rather than the spin) are considered as new root nodes. On these root nodes, we repeat the steps above - partitioning the child nodes in the current coupling matrix, performing star-to-chain transformation on each of the partitions, and then turning each of the resulting chains back into a star geometry with a new central node. This procedure is repeated recursively, until every layer of $G$ has been traversed and the resulting root nodes in the current coupling geometry correspond to leaf nodes in $G$. At this point, we have transformed an arbitrary initial coupling matrix $\mathbf{\Gamma}$ into a one with a geometry matching that of $G$. These recursive steps are shown in Fig.~\ref{fig: figure 1}, transforming the third to fourth geometry and the fourth to fifth geometry, with a total of three recursions of the steps above required to arrive at the three-depth target geometry shown in the right-most panel of Fig.~\ref{fig: figure 1}.

\section{Frequency Resolved Bath Population \label{app:frequency_bath_pops}}
The generalised bath transformation is a unitary rotation of the bosonic modes of the bath.  As such, it is possible to access occupations in the original star representation, in which the purely bath Hamiltonian is diagonal with each orbital associated with a distinct frequency, from the one-body reduced density matrix, $\rho_{ij}(t) = \langle \hat{b}_i^\dagger \hat{b}_j\rangle(t)$ of the bath in any geometry.

Writing the original star representation orbitals in terms of our generalised tree mapped orbitals 
\begin{equation}
\hat{a}_k = \sum_j \mathbf{U}_{kj} \hat{b}_j,
\end{equation}
we obtain the star representation occupations as
\begin{equation}
    n_k(t) = \langle \hat{a}_k^\dagger \hat{a}_k\rangle(t) =\sum_{ij}\mathbf{U}_{ki}^*\mathbf{U}_{kj} \rho_{ij}(t).
\end{equation}

Calculations were performed using tensor network simulations of tree and chain representations of the environment with each local bosonic Hilbert space truncated to a dimension of two (a single qubit encoding).  The differences reported in the main text are obtained by comparing to converged \texttt{pyTTN}~\cite{lindoy2025} tensor network calculations operating directly in the star representation and that use local Hilbert space dimensions of $80$ for each bosonic mode.

\section{Mixed-integer programming for qubit layouts}

Given access to arbitrary interaction spin-boson geometries via our generalised tree transformation, we wish to find the subtree of qubits on the quantum computer (and corresponding spin-boson bath geometry) that minimises the circuit noise. We formulate and solve this as a mixed integer programming problem as follows.

\subsubsection{Input}
We are given as input a device graph $G=(V,E)$ where $V$ are physical qubits on the device and $E$ are the couplers for which valid CZ gate calibration data is available. We assign to each edge $e\in E$ a fidelity $F_e=1-\mathcal{E}^\text{CZ}_e$ where $\mathcal{E}^\text{CZ}_e$ is the CZ error rate of the coupler from the most recent calibration data for the day of the experiment; available via the \texttt{qiskit\_ibm\_runtime} client. We are also given $r\in V$ a qubit chosen to represent the spin and $K=1+N_\text{b}$ the total number of modes (spin with bath) in our system-bath Hamiltonian. Let $B$ be the maximum lattice degree of $G$ ($B=3$ for heavy-hex processors such as \texttt{ibm\_boston}).

\subsubsection{Problem}
Our problem is to find a subtree $G'_r\coloneqq(V',E')$ of $G$ which has the following properties:
\begin{itemize}
    \item $G'_r$ has $K$ vertices ($|V'|=K$).
    \item $G'_r$ contains the root node ($r\in V'$) with $r$ of degree $B$.
    \item Removing $r$ from $G'$ leaves $B$ branches whose size differ by at most one: each is of size $q$ or $q+1$ where $q=\lfloor(K-1)/B\rfloor$.
    \item $G'_r$ maximises the product $\prod_{e\in E'}F_{e}$ over its subtree edges. Equivalently, it minimises $\sum_{e\in E'}(-\log(F_e))$ which is a cost function linear in $E'$.
\end{itemize}
This is a variant of the $k$-cardinality tree problem, which is NP-hard in general~\cite{fischetti1994weighted}.

\subsubsection{Formulation}

We require $\deg_G(r)=B$ and define the seed $S=\{s_b, b=1,\dots,B\}$ as the nodes that are direct neighbours of root node, $r$, i.e. the qubits directly connected to the spin. An arc is defined as a directed edge written $u\rightarrow v$ for nodes $u,v$. On the quantum processor, a coupler is undirected, however, our formulation requires these directions in order to identify the parent of a node in each tree. We define the arcset $A$ that lists every directed edge that the solver may choose. This will consist of $u\rightarrow v$ and $v\rightarrow u$ for all $(u,v)\in E$ given $u\neq r, v\neq r$ as well as $r\rightarrow u$ for all $(r,u)\in E$ (but not $u\rightarrow r$).

The requirement for each node to have one parent is insufficient for us to ensure a connected tree (closed loops satisfy this property and will break the tree structure). To constrain candidate solutions to be tree like, we use the flow-commodity concept from network-flow theory. Each node will have an associated value of some resource. This resource will be generated from the root and transferred to the other vertices in the tree only via selected arcs. A selected vertex must consume one unit of flow and pass the rest onto its children. Requiring each vertex to consume a unit of flow ensures that all selected vertices must be connected to the root in order to receive that flow, thereby removing the possibility of disconnected (loop-like) sections of the subgraph. We will use $B$ different flow quantities - one for each branch - via a multi-commodity flow formulation~\cite{magnanti1995optimal}.

We define the following variables

\begin{itemize}
    \item $B\times(|V|-1)$ vertex variables $y_v^b$ where $v\in V\backslash\{r\}$ and $b\in\{1,\dots,B\}$. These will be used to track which qubits are selected as bath modes. $y_v^b=1$ if $v$ is in branch $b$ and $y_v^b=0$ if not. 
    \item $B\times|A|$ arc variables $a_{u,v}^b$ where $(u\rightarrow v)\in A$ and $b\in\{1,\dots,B\}$. These are used to track which couplers connect up bath qubits as well as the direction of the tree from the root $r$. $a_{u,v}^b=1$ if arc $(u\rightarrow v)$ is in branch $b$, $a_{u,v}^b=0$ otherwise.
    \item $B\times|A|$ flow variables $f_{u,v}^b$ where $(u\rightarrow v)\in A$ and $b\in\{1,\dots,B\}$. These will be used to track the flow through each of the branches ensuring that the graphs have tree like structure as well as the required number of vertices in each branch.
\end{itemize} 

Using these variables, we construct the mixed integer programming formulation of our problem as follows:

\begin{align}
\min\quad & \sum_{b=1}^{B}\sum_{(u,v)\in A} c_{uv}\,a^b_{uv}, \qquad c_{uv}=-\log F_{uv}\\
\text{s.t.}\quad
& \textstyle\sum_b y^b_v \le 1 && \forall v\neq r && \text{(disjoint branches)} \label{eqn: mip disjoint}\\
& \textstyle\sum_{v}\sum_b y^b_v = K-1 && && \text{(tree size)} \label{eqn: mip size}\\
& q \le \textstyle\sum_v y^b_v \le q+1 && \forall b && \text{(balance)} \label{eqn: mip balance}\\
& a^b_{r s_b}=1,\; a^b_{rs}=0\ (s\ne s_b) && \forall b && \text{(seed of branch $b$)} \label{eqn: mip seed}\\
& \textstyle\sum_{u} a^b_{uv} = y^b_v && \forall v\neq r,b && \text{(one parent)} \label{eqn: mip parent}\\
& \textstyle\sum_{u} f^b_{uv} - \sum_{w} f^b_{vw} = y^b_v && \forall v\neq r,b && \text{(each vertex consumes 1 unit)} \label{eqn: mip flow}\\
& 0 \le f^b_{uv} \le C_{uv}\,a^b_{uv} && \forall (u,v)\in A,\,b && C_{rs}=q+1,\ C_{uv}=q\ u\neq r \label{eqn: mip total flow}\\
& a^b_{uv} \le y^b_u && \forall (u,v)\in A,\ u\ne r,\ b && \text{(parent in same branch)} \label{eqn: parent branch}\\
& a^b_{uv}+a^b_{vu} \le 1 && \forall \{u,v\}\in E,\ r\notin\{u,v\},\ b \label{eqn: mip arc}\\
& y,\,a \in \{0,1\} \label{eqn: mip variables}.
\end{align}

In the following, we show that the mixed integer programming formulation defines the space of tree geometries that we are looking for, namely balanced $B$-branched subtrees. A balanced $B$-branch subtree consists of an edge set $T \subseteq E$ with vertex set $V'$ ($r$ plus every endpoint of $T$) such that:
\begin{enumerate}[label={T\arabic*.}]
    \item $G' = (V',T)$ is a tree with $K$ vertices containing $r$,
    \item $r$ has degree $B$ in $G'$,
    \item Each of the $B$ components of $G'-r$ has $q$ or $q+1$ vertices.
\end{enumerate}
In Lemma~\ref{lem: lemma 1} we show that the MIP constraints always lead to a balanced $B$-branch subtree. In Lemma~\ref{lem: lemma 2} we show that every balanced $B$-branch subtree satisfies the MIP constraints.

\begin{lemma}\label{lem: lemma 1}
Let $(y, a, f)$ satisfy~\eqref{eqn: mip disjoint} -- \eqref{eqn: mip variables}, and let $T = \{(u,v) : a_{u,v}^b = 1\text{ for some } b\}$. Then $T$ is a balanced $B$-branch subtree, the components of $G'-r$ are the sets $V'_b = \{v : y_v^b = 1\}$.
\end{lemma}
\begin{proof}
We prove this by showing that $T$ constructed in this way satisfies properties T1-3 above.

\textbf{Branches are disjoint and contain a total of $K-1$ vertices:} Let $V'_b = \{v \neq r : y_v^b = 1\}$ and $V' = \{r\} \cup V'_1 \cup ... \cup V'_B$. Let $A_b = \{(u,v) \in A : a_{u,v}^b = 1\}$ be the selected arcs of branch $b$. From constraint~\eqref{eqn: mip variables} $y$ is binary and \eqref{eqn: mip disjoint} places $v\neq r$ in at most one $V'_b$. Therefore, $V'_1, ..., V'_B$ are pairwise disjoint. Then from~\eqref{eqn: mip size}, $|V'|=K$.

\textbf{Every selected arc stays within its own branch:} Take $(u\rightarrow v)\in A_b$. From the construction of the arcset $v\neq r$. $a_{u,v}^b$ is one of the non-negative terms in the sum in \eqref{eqn: mip parent}, therefore $y_v^b \geq1$ and the head of the arc $v$ is in branch $b$. If $u\neq r$ then from \eqref{eqn: parent branch} $y_u^b\geq1$ and so $u$ is also in branch $b$. If $u=r$ then the seeds constraint \eqref{eqn: mip seed} forces $v=s_b$ to be in $b$. Therefore $A_b$ consists of a seed node $s_b$ connected to $r$ and arcs in which the head and tail both remain in the branch. From $\eqref{eqn: mip disjoint}$, $s_b$ only exists in one branch, hence the branches are disjoint.

\textbf{Every non-root vertex has one parent:} For $v\in V'_b$, the RHS of~\eqref{eqn: mip parent} is 1 and since variables on the LHS are binary exactly one of these arcs is equal to 1. For $v\notin V'_b$ the RHS is zero and so $v$ has no parents in $b$. Combining this with~\eqref{eqn: mip disjoint} means every vertex in $V'$ has one parent except $r$ which has none.

\textbf{Every branch can be reached from the root (the flow argument):}  We'll show this by contradiction. Let $R_b$ be the vertices in $b$ reachable from $r$ via arcs $A_b$ and let $D=V'_b\backslash R_b$ be the branch $b$ vertices cut-off from $r$. Suppose $D\neq\emptyset$ (this is what will be contradicted). If we sum the flow constraint from \eqref{eqn: mip flow} over all $v\in D$, keeping only arcs in $A_b$ (every other arc has $f^b_{uv}=0$ by~\eqref{eqn: mip total flow}), we get
\begin{equation}
    \sum_{v\in D}\sum_{u\in P(v)} f^b_{uv} - \sum_{v\in D}\sum_{w\in C(v)} f^b_{vw} = |D|\quad\text{(to be contradicted)} \label{eqn: flow arg contradiction}
\end{equation}
where $P(v)$ is the parent of $v$ (tail of arcs of $A_b$ into $v$) and $C(v)$ are the children of $v$ (heads of arcs of $A_b$ out of $v$). On the LHS, terms corresponding to arcs whose head and tail both belong in $D$ cancel and so the LHS is equal to
\begin{equation}
    \underbrace{\sum_{(u\to v)\in A_b :\, u \notin D,\, v\in D} f^b_{uv}}_{\text{flow entering }D} - \underbrace{\sum_{(v\to w)\in A_b :\, v \in D,\, w\notin D} f^b_{vw}}_{\text{flow leaving }D}
\end{equation}

By the lower bound in \eqref{eqn: mip total flow} the flow leaving $D$ is greater than or equal to 0. 

For the flow entering $D$, suppose some arc $(u\to v)\in A_b$ has $u\notin D$ and $v\in D$. If $u=r$ then $v=s_b$ by~\eqref{eqn: mip seed}, so $v\in R_b$. If $u\neq r$ then $u\in V'_b$ (since \textit{every selected arc stays within its own branch}) and $u\notin D$, so $u\in R_b$; extending its path by $(u\to v)$ puts $v\in R_b$. Either way $v\notin D$, a contradiction. So no arc of $A_b$ enters $D$, the first sum is empty, and the flow entering $D$ is zero.

Therefore the LHS of~\eqref{eqn: flow arg contradiction} is at most zero, but the right hand side $|D|\geq1$. Thus there is a contradiction and it follows that $D=\emptyset$.

\textbf{Every tree edge is counted once and there are $K-1$ of them:} First, no edge can be included in two branches as a consequence of our statement \textit{every selected arc stays within its own branch}. Secondly, the arcs $(u\rightarrow v)$ and $(v\rightarrow u)$ cannot both be included in the tree: this would imply $u,v$ are each others parents via our statement \textit{every non-root vertex has one parent} which would contradict our statement \textit{every branch can be reached from the root}. Thus the total number of edges is given by 
\begin{equation}
    \sum_b |A_b| = \sum_b \sum_{v \neq r, u\in P(v)} a^b_{u,v} = \sum_b \sum_{v\neq r}y^b_v = K-1,
\end{equation}
using the single parent criterion~\eqref{eqn: mip parent} and tree size criterion~\eqref{eqn: mip size}.

\textbf{The root has degree $B$:} Edges at $r$ only come from root-parent arcs. By \eqref{eqn: mip seed} the selected arcs are exactly $\{(r,s_1), \dots, (r,s_B)\}$. These are distinct so $\text{degree}(r)=B$. This proves T2.

\textbf{$G'=(V',T)$ is a tree:} By our statement \textit{every branch can be reached from the root}, every vertex in $V'$ is connected to $r$. And from our statements \textit{branches are disjoint and contain a total of $K-1$ vertices} and \textit{Every tree edge is counted once and there are $K-1$ of them}, $G'$ has $K$ vertices and $K-1$ edges. A connected graph with $K$ vertices and $K-1$ edges is a tree, thereby proving T1.

In $G'-r$ (the selected tree with root removed), each $V'_b$ is connected because arcs arising from $s_b$ remain in $A_b$ as a result of our statement \textit{every branch can be reached from the root}. No arcs join two different branches from our statement \textit{every selected arc stays within its own branch}. Therefore, components of $G'-r$ are exactly $V'_1,\dots,V'_B$, and $V'_b$ contains exactly one neighbour of $r$ namely $s_b$.

\textbf{The branch sizes are balanced:} The balance constraint~\eqref{eqn: mip balance} combined with our statement \textit{branches are disjoint and contain a total of $K-1$ vertices} implies T3.

\end{proof}

\begin{lemma}\label{lem: lemma 2}
    For every balanced $B$-branch subtree $T^*$ with vertex set $V'^*$, some feasible $(y, a, f)$ exists.
\end{lemma}
\begin{proof}
By T2 the root of $T^*$ has $B$ neighbours in $T^*$. Since $T^*\subseteq G$ and $\deg_G(r)=B$, these are exactly the seeds $s_1,\dots,s_B$. Label the root vertex $r$ and the vertices connected to it $\{s_1,\dots,s_B\}$. Produce an arc set of $T^*$ by orienting each edge away from $r$ such that each $v\in V'^*\backslash \{r\}$ has one parent $p(v)$. Let $W_b$ be the component of $T^*-r$ containing $s_b$. Let $\sigma(v)$ be the number of vertices in the subtree below $v$ including $v$.

Let variables $y_v^b=1$ if $v\in W_b$, $a^b_{u,v}=1$ if $u=p(v)$ and $v\in W_b$ and $f^b_{u,v}=\sigma(v)$ if $a^b_{u,v}=1$. Remaining variables are 0 otherwise. For every $v \in V'^* \backslash \{r\}$, the arc $(p(v)\rightarrow v)$ is in $A$, hence the variables correspond to a MIP mapping of $T^*$. 

Remaining constraints \eqref{eqn: mip disjoint}--\eqref{eqn: mip variables} hold from the definitions of the balanced $B$-branch tree $T^*$. The capacity constraint \eqref{eqn: mip total flow} holds since $\sigma(s_b)=|W_b|\le q+1$ and, for $p(v)\neq r$, $\sigma(v)\le|W_b|-1\le q$
\end{proof}

Together Lemmas~\ref{lem: lemma 1} and \ref{lem: lemma 2} show that valid solutions to the MIP problem correspond to the space of balanced subtrees that we want to search over. Each edge of the corresponding balanced subtree $T$ is selected by exactly one arc variable and so the minimisation objective corresponds to $\sum_{e\in T}-\log F_e$ and an optimal MIP solution equals $G'_r$.

\subsubsection{Solution}

We solved each MIP instance using \texttt{SCIP}~\cite{hojny2025scip, achterberg2008constraint, achterberg2009scip} which uses a branch-and-cut-and-price algorithm. This was called via Python wrapper \texttt{PySCIPOpt}~\cite{maher2016pyscipopt}. We solved a separate MIP instance for each possible value of $r$ corresponding to a qubit with three neighbours on the \texttt{ibm\_boston} quantum processor. Of the 48 valid choices of $r$, 8 were proven infeasible and the remaining 40 were solved to proven optimality. Solve times were 4.8--72s per root with median time 36s. For the layout used for classical and quantum simulation we chose $r$ and corresponding solution $G'_r$ with the smallest value of cost function $\sum_{e\in E'}(-\log(F_e))$.

\section{Classical simulations}

\begin{figure*}
\includegraphics{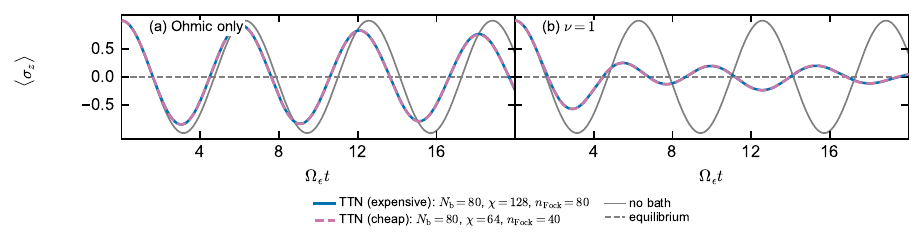}
    \caption{TTN of models in Fig.~\ref{fig: figure 3} comparing dynamics with a relatively small values of TTN bond dimension, bosonic Fock space truncation and number of bath modes to relatively large values of these.}
    \label{fig: pyttn convergence 2}
\end{figure*}

\begin{figure*}
\includegraphics{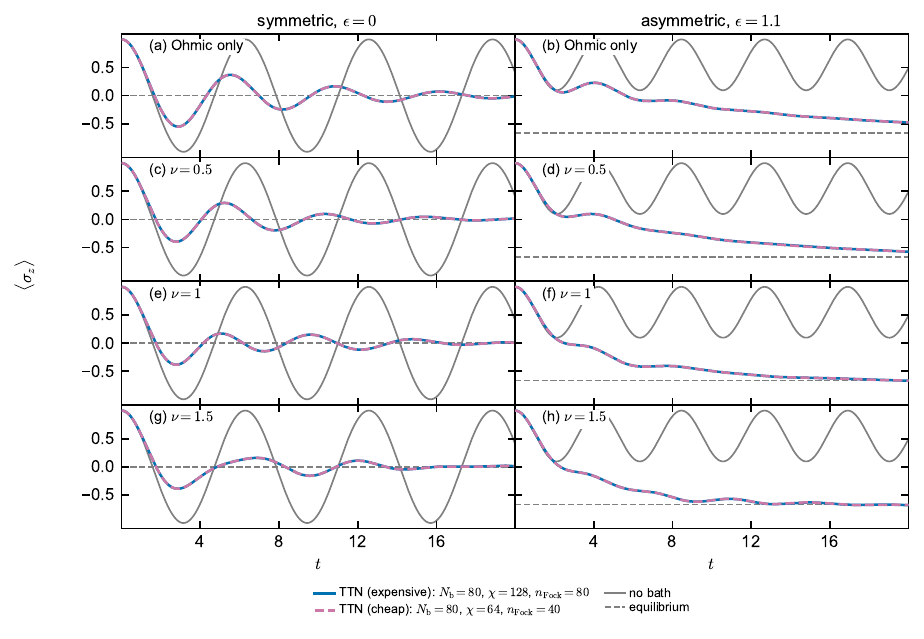}
    \caption{TTN simulation of models in Fig.~\ref{fig: figure 4} comparing dynamics with a relatively small values of TTN bond dimension, bosonic Fock space truncation and number of bath modes to relatively large values of these.}
    \label{fig: pyttn convergence}
\end{figure*}

The classical reference values were obtained from tree-tensor-network (TTN) simulations performed using the \texttt{pyTTN} software package~\cite{lindoy2025}. To confirm that our classical reference values are well converged in terms of simulation parameters, we do two sets of simulations with different configurations. The first uses a maximum allowed bond dimension of 64, 80 bath modes and 40 Fock states per bath mode. The second uses a maximum bond dimension 128, 80 bath modes and 80 Fock states. This latter configuration is also used when producing the reference values in the main text. 
The results of these simulations are shown in Fig.~\ref{fig: pyttn convergence 2} for $\omega_c=0.25$ (corresponding to experiments in Fig.~\ref{fig: figure 2}(c) and Fig.~\ref{fig: figure 3} in the main text) and Fig.~\ref{fig: pyttn convergence} for $\omega_c=1$ (corresponding to experiments in Figs.~\ref{fig: figure 2}(d,e) and Fig.~\ref{fig: figure 4} in the main text). The figures show that the difference between the two different \texttt{pyTTN} settings are negligible, thus we are confident that the reference values in the main text are well converged.

\section{Hardware settings}

As described in the main text our evolution circuits were constructed using a first-order Trotter scheme. For the chain geometry, a single Trotter step required a two-qubit gate depth of 4. For the tree geometry, a single Trotter steps had a larger two-qubit gate depth of 6 owing to the maximum branching factor of 3 in the interaction graph (compared to 2 for the chain). To balance Trotter error with hardware noise, we used a variable number of Trotter steps for different ranges of $t$. For $0<t<2.5$ we used 8 Trotter steps, and increased the number of Trotter steps by one for every increase of 2.5 units of $t$. The maximum number of Trotter steps was therefore 15 for the symmetric spin and 13 for the biased spin. For the symmetric spin this corresponds to maximum two-qubit gate of depths 60 and 90 for the chain and tree geometries respectively and for the biased spin depths of 52 and 78.

Hardware experiments were run on two separate days with all data (chain and tree). Experiments for $\epsilon=0$ with Ohmic bath, $\epsilon=0$ with $\nu=0.5$, $\epsilon=0$ with $\nu=1$ were all run on the first day and $\epsilon=1.1$ with Ohmic bath,  $\epsilon=1.1$ with $\nu=0.5$, $\epsilon=0$ with $\nu=1$, $\epsilon=1.1$ with $\nu=1$,  $\epsilon=1.5$ with $\nu=1.5$ were all run on the second day. Calibration data used for to perform the MIP optimisation of the geometry were the latest available calibration data for each day available, collected using the \texttt{qiskit\_ibm\_runtime} client.

\begin{figure*}
    \includegraphics{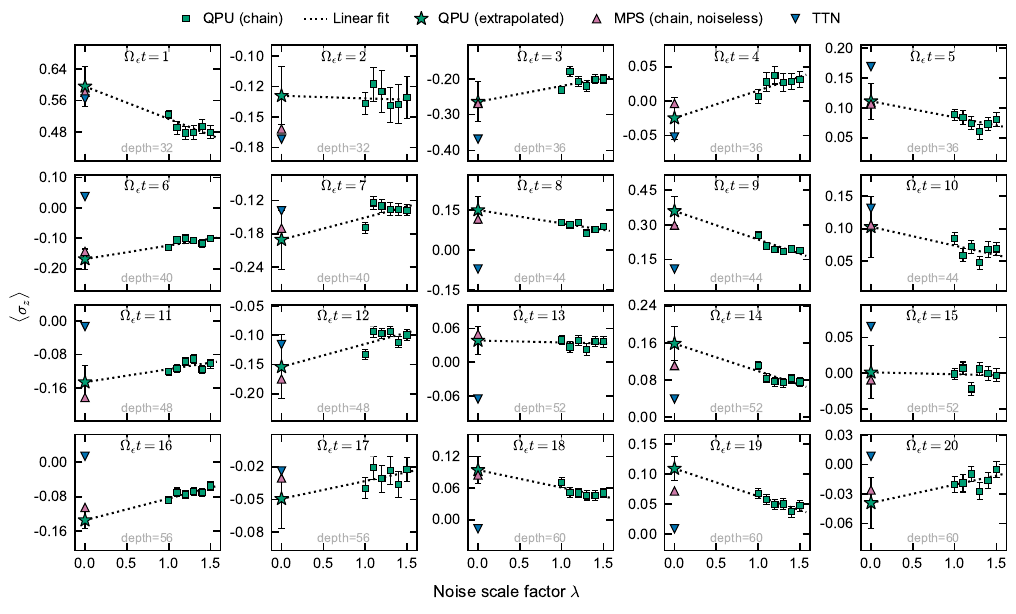}
    \caption{Zero noise extrapolation for chain geometry experiment in Fig.~\ref{fig: figure 2}(a)}
    \label{fig: zne 1}
\end{figure*}

\begin{figure*}
    \includegraphics{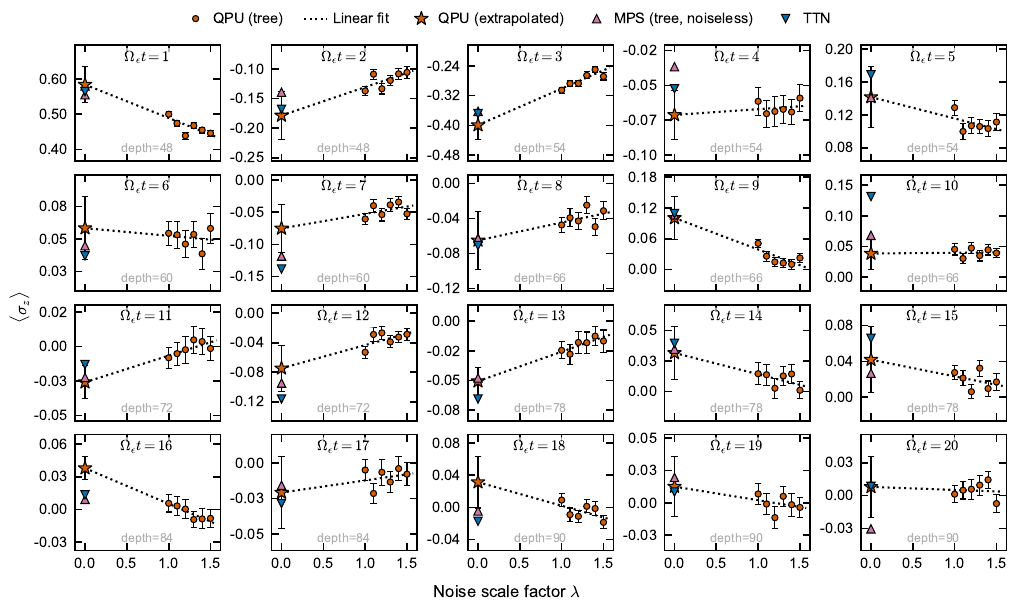}
    \caption{Zero noise extrapolation for MIP tree geometry experiment in Fig.~\ref{fig: figure 2}(a)}
    \label{fig: zne 2}
\end{figure*}

\begin{figure*}
    \includegraphics{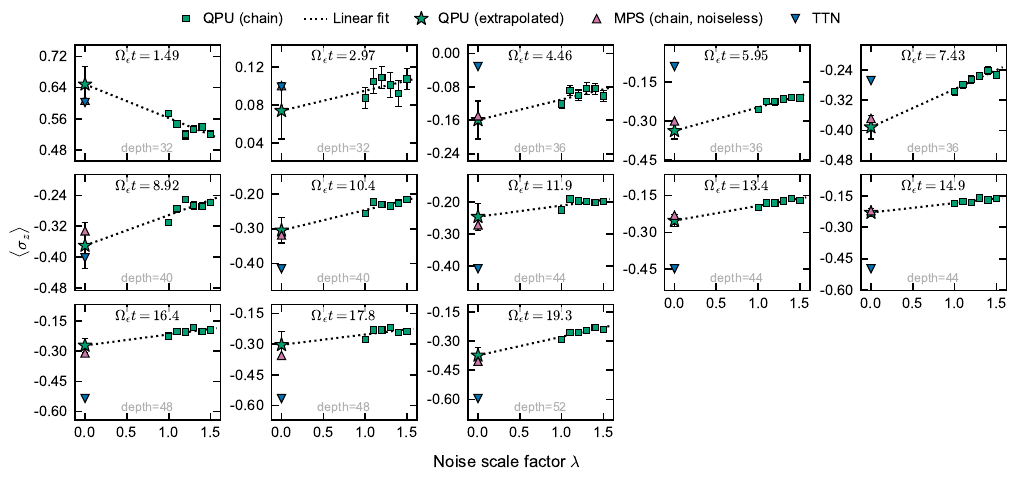}
    \caption{Zero noise extrapolation for chain geometry experiment in Fig.~\ref{fig: figure 2}(b)}
    \label{fig: zne 3}
\end{figure*}

\begin{figure*}
    \includegraphics{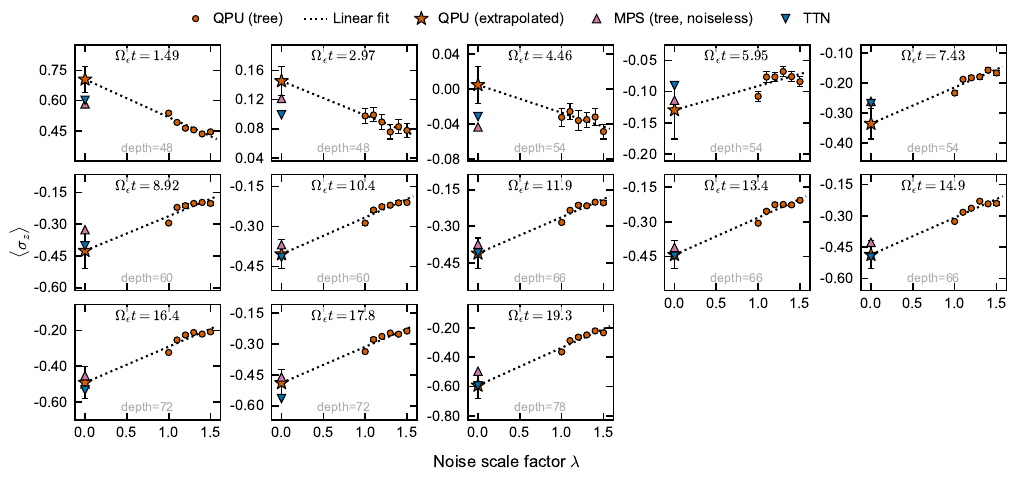}
    \caption{Zero noise extrapolation for MIP tree geometry experiment in Fig.~\ref{fig: figure 2}(b)}
    \label{fig: zne 4}
\end{figure*}

Multiple different error mitigation methods were used for the classical data. All experiments were run with 20,000 shots per expectation value using dynamical decoupling with an $XpXm$ sequence, measurement mitigation with 100 randomisations, gate and measurement twirling with 100 randomisations and zero noise extrapolation (ZNE) with noise extrapolation factors of 1.1, 1.2, 1.3, 1.4, 1.5, using a linear fit. Examples of the ZNE extrapolation for the $\epsilon=0, \nu=1$ and $\epsilon=1.1, \nu=1$ experiments with both chain and tree geometry are shown in Figs.~\ref{fig: zne 1}, ~\ref{fig: zne 2}, ~\ref{fig: zne 3}, ~\ref{fig: zne 4}.



\section{Analysis of damped oscillations}\label{sec: fitting}

To perform analytical comparison of the symmetric spin dynamics measured on hardware with classical computations we fit each time-series to $\langle \hat{\sigma}_z(t) \rangle$ with a with a sum of damped oscillations and
a non-oscillating relaxation. We use a generalised version of the heuristic fit function of Goulko et al.~\cite{goulko2025transient}:

\begin{equation}
  \langle \hat{\sigma}_z(t) \rangle \simeq
  \sum_{k=1}^{K} a_k \cos\!\left(\Omega_k t + \phi_k\right) e^{-\gamma_k t}
  + b\, e^{-\Gamma t} + c .
  \label{eq:damped_fit}
\end{equation}

Here $\Omega_k$ and $\gamma_k$ are the frequency and damping rate of the $k$th oscillation,
$\Gamma$ is the rate of the incoherent relaxation, and $c$ is the value it relaxes towards. We use $K = 1$
for the Ohmic-only bath and $K = 2$ for the baths with the vibrational peak, in which we expect coupling to the spin to introduce an additional oscillation. This fitting function matches that of Ref.~\cite{goulko2025transient} with $K = 1$.

Each of our hardware experiments consists of zero-noise extrapolated expectation values at times $t_n = n$ for $n = 1,2, \dots, 20$ along with their standard errors. We will denote these by $z_n$ and $\sigma_n$. Following
Ref.~\cite{goulko2025transient}, rather than impose the initial condition
$\langle \hat{\sigma}_z(0) \rangle = 1$ as a constraint we add it as a data point
$t_0=0, z_0=1$ with error $\sigma_0 = 10^{-4}$. Each hardware fit minimises
\begin{equation}
  \chi^2(\boldsymbol{\theta}) =
  \sum_{n=0}^{20} \left( \frac{z_n - f(t_n; \boldsymbol{\theta})}{\sigma_n} \right)^2 ,
  \label{eq:chi2}
\end{equation}
where $f(t; \boldsymbol{\theta})$ is the RHS of \eqref{eq:damped_fit} and
$\boldsymbol{\theta} = (a_k, \Omega_k, \phi_k, \gamma_k, b, \Gamma, c)$ are the $4K + 3$
fitting parameters.

We impose bounds on our fit parameters $0 \le a_k \le 2$, $0.05 \le \Omega_k \le \pi$,
$0 \le \gamma_k \le 10$, $|b| \le 2$, $|c| \le 1$ and $1/T \le \Gamma \le 10$, with
$|\phi_k| \le 2\pi$. Here $T = 20$ is the length of the time window, and $\pi$ is the Nyquist
frequency of the unit time step used. The bound $|c| \le 1$ follows from the allowed values of expectation values
$|\langle \hat{\sigma}_z \rangle| \le 1$. The lower bound on $\Gamma$ serves to remove a degeneracy:
within the time window $T$, relaxation slower than $1/T$ cannot be distinguished from a constant, so
$b$ and $c$ could trade off against each other without limit.

The TTN reference has no statistical noise. We fit it with unweighted least
squares using data at times $t = 0, 0.1, \dots, 20$; quoting no uncertainties for its fit parameters.

For each data set, we perform 60 independent fits with different initial parameters. Following Ref.~\cite{goulko2025transient}, the uncertainty of each hardware fit parameter combines a systematic and statistical contribution in quadrature. The statistical error comes from the covariance
matrix $C = (J^{\mathsf{T}} J)^{-1}$ of the weighted residuals at the best minimum, where $J$ is
their Jacobian. When $\chi^2_{\min}/(N - p) > 1$, where $N - p$ is the number of degrees of freedom, $C$ is
multiplied by $\chi^2_{\min}/(N - p)$. This is equivalent to enlarging the error bars of the data
until $\chi^2/(N - p) = 1$. The systematic error is the standard deviation of the parameter over every
minimum, among the 60 starts, with
$\chi^2 \le \chi^2_{\min} + \max\left(1, \chi^2_{\min}/\nu\right)$. These minima are
statistically indistinguishable from the best, and their oscillations are matched by ordering
them by frequency. We count an oscillation as being resolved by the data only if the uncertainty of its
frequency is at most the spectral resolution, $\sigma_{\Omega_k} \le 2\pi/T$.

For a series of data sampled at $N$ evenly spaced times $t_n$, we define the spectrum of its oscillating
part as
\begin{equation}
  S(\omega) = \frac{2}{N}
  \left| \sum_{n} \left( z_n - b\, e^{-\Gamma t_n} - c \right) e^{-i \omega t_n} \right| ,
\end{equation}
where $b$, $\Gamma$ and $c$ are taken from the fit. This gives the Fourier transform of the data with the constant and decaying background removed allowing us to resolve the damped oscillatory signal in the data.

\begin{figure*}
\includegraphics{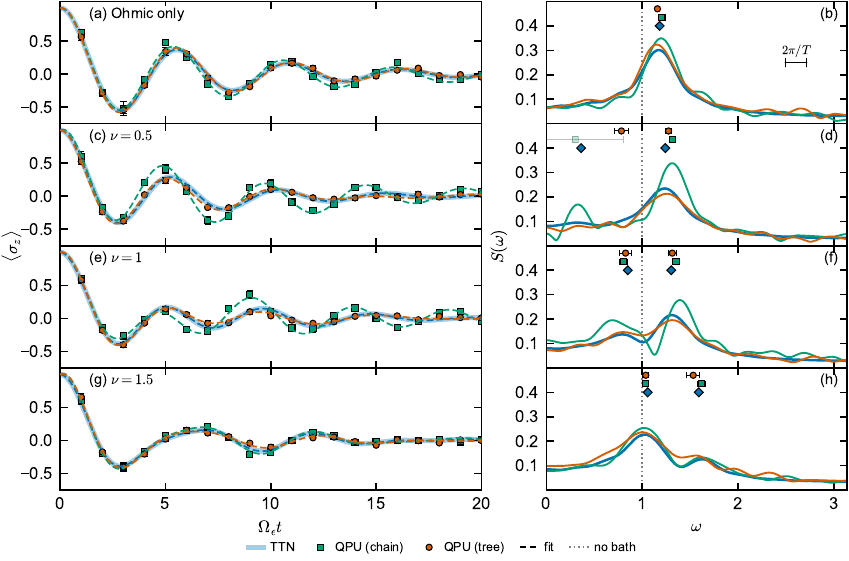}
    \caption{Left: population dynamics for the symmetric spin with varying baths studied in Figs~\ref{fig: figure 4}(a,c,e,g) including TTN (solid line) and QPU data (markers) and damped oscillation fits (dashed lines). In panel (a), one oscillatory mode is used for Ohmic-only bath and in panels (c,e,g), two oscillations for baths with Lorentzian peaks. Right: Fourier transformation of oscillatory parts of the fits showing frequency-space spectral weight for the three simulation methods. Markers here (arbitrary y-position) correspond to the fit frequency $\Omega_k$, the vertical dashed line is the bare-bath frequency for reference.}
    \label{fig: damped fit}
\end{figure*}

The result of this fitting procedure is shown in Fig.~\ref{fig: damped fit} for symmetric spin with the four baths considered in Fig.~\ref{fig: figure 4}, along with their corresponding spectra $S(\omega)$. Numerical values for the fit parameters and their uncertainties are shown in Table~\ref{tab: fit params}. On this grid the spectral resolution is $2\pi/T \approx 0.31$. The spectra
therefore serve only to identify the oscillations present. The fits determine the precise values of $\Omega_k$ and
$\gamma_k$.

\begin{table*}
\caption{Fit parameters of Eqn.~\eqref{eq:damped_fit} for the symmetric spin ($\epsilon=0$) coupled to the bath with $\omega_c=1$. Hardware uncertainties are one standard error, combining statistical error with the spread over equivalent minima. TTN data have no statistical noise, so no uncertainties have been quoted. $^*$At its lower bound, $\Gamma = 1/T$, where $b$ and $c$ are strongly correlated. $^\dagger$Not resolved by the data: $\sigma_{\Omega_k} > 2\pi/T$.}
\label{tab: fit params}
\begin{ruledtabular}
\begin{tabular}{llcccccccc}
Bath & Series & $k$ & $a_k$ & $\Omega_k$ & $\phi_k$ & $\gamma_k$ & $b$ & $\Gamma$ & $c$ \\
\hline
Ohmic only & TTN & 1 & $0.87$ & $1.18$ & $-0.38$ & $0.15$ & $0.20$ & $1.58$ & $0.00$ \\
 & QPU (chain) & 1 & $0.79 \pm 0.08$ & $1.21 \pm 0.01$ & $-0.29 \pm 0.08$ & $0.11 \pm 0.01$ & $0.26 \pm 0.07$ & $0.53 \pm 0.28$ & $-0.03 \pm 0.01$ \\
 & QPU (tree) & 1 & $0.92 \pm 0.09$ & $1.16 \pm 0.01$ & $-0.26 \pm 0.07$ & $0.15 \pm 0.01$ & $0.11 \pm 0.09$ & $0.75 \pm 1.00$ & $0.00 \pm 0.01$ \\
\hline
$\nu=0.5$ & TTN & 1 & $0.09$ & $0.36$ & $-0.45$ & $0.16$ & $0.22$ & $1.16$ & $0.00$ \\
 &  & 2 & $0.76$ & $1.24$ & $-0.40$ & $0.19$ &  &  &  \\
 & QPU (chain) & 1$^\dagger$ & $0.18 \pm 1.49$ & $0.30 \pm 0.50$ & $0.54 \pm 2.25$ & $0.05 \pm 0.36$ & $0.39 \pm 8.62$ & $0.05 \pm 4.46^{*}$ & $-0.20 \pm 9.78$ \\
 &  & 2 & $0.69 \pm 0.07$ & $1.32 \pm 0.01$ & $-0.31 \pm 0.07$ & $0.10 \pm 0.01$ &  &  &  \\
 & QPU (tree) & 1 & $0.05 \pm 0.05$ & $0.78 \pm 0.07$ & $-2.53 \pm 0.95$ & $0.03 \pm 0.08$ & $0.29 \pm 0.14$ & $1.06 \pm 0.87$ & $-0.01 \pm 0.01$ \\
 &  & 2 & $0.83 \pm 0.10$ & $1.28 \pm 0.03$ & $-0.42 \pm 0.17$ & $0.21 \pm 0.02$ &  &  &  \\
\hline
$\nu=1$ & TTN & 1 & $0.26$ & $0.85$ & $-0.87$ & $0.17$ & $0.23$ & $1.64$ & $0.00$ \\
 &  & 2 & $0.65$ & $1.30$ & $-0.32$ & $0.17$ &  &  &  \\
 & QPU (chain) & 1 & $0.65 \pm 0.10$ & $0.81 \pm 0.04$ & $-0.53 \pm 0.17$ & $0.23 \pm 0.04$ & $0.03 \pm 0.17$ & $0.06 \pm 1.66$ & $0.00 \pm 0.21$ \\
 &  & 2 & $0.42 \pm 0.05$ & $1.35 \pm 0.01$ & $0.06 \pm 0.11$ & $0.06 \pm 0.01$ &  &  &  \\
 & QPU (tree) & 1 & $0.15 \pm 0.10$ & $0.83 \pm 0.07$ & $-0.44 \pm 0.67$ & $0.10 \pm 0.06$ & $0.21 \pm 0.19$ & $1.16 \pm 1.83$ & $0.00 \pm 0.01$ \\
 &  & 2 & $0.73 \pm 0.14$ & $1.31 \pm 0.04$ & $-0.48 \pm 0.27$ & $0.23 \pm 0.03$ &  &  &  \\
\hline
$\nu=1.5$ & TTN & 1 & $0.76$ & $1.06$ & $-0.51$ & $0.20$ & $0.16$ & $2.24$ & $0.00$ \\
 &  & 2 & $0.19$ & $1.59$ & $-0.13$ & $0.12$ &  &  &  \\
 & QPU (chain) & 1 & $0.75 \pm 0.10$ & $1.04 \pm 0.02$ & $-0.34 \pm 0.13$ & $0.17 \pm 0.02$ & $0.11 \pm 0.12$ & $0.51 \pm 0.62$ & $0.00 \pm 0.01$ \\
 &  & 2 & $0.19 \pm 0.07$ & $1.62 \pm 0.04$ & $-0.29 \pm 0.38$ & $0.12 \pm 0.05$ &  &  &  \\
 & QPU (tree) & 1 & $0.89 \pm 0.14$ & $1.04 \pm 0.03$ & $-0.42 \pm 0.18$ & $0.24 \pm 0.03$ & $0.05 \pm 0.21$ & $0.05 \pm 4.27^{*}$ & $-0.03 \pm 0.22$ \\
 &  & 2 & $0.17 \pm 0.11$ & $1.53 \pm 0.07$ & $-0.14 \pm 0.54$ & $0.15 \pm 0.07$ &  &  &  \\
\end{tabular}
\end{ruledtabular}
\end{table*}

\end{document}